\documentclass[aps,pra,reprint,amsmath,amssymb,groupedaddress]{revtex4-2}
\usepackage[OT1]{fontenc}
\usepackage{graphicx}
\newcommand{\ket}[1]{|#1\rangle}
\newcommand{\prj}[1]{|#1\rangle\langle #1|}
\newcommand{\E}{\mathbb E}
\newcommand{\C}{\mathbb C}
\newcommand{\id}{\mathbb I}
\newcommand{\tr}{\operatorname{Tr}}
\newcommand{\sym}{\operatorname{Sym}}
\newcommand{\kb}{k_{\mathrm B}T}
\newcommand{\unit}{k_{\mathrm B}T\ln 2}
\newcommand{\var}{\operatorname{Var}}
\newcommand{\wa}{w_A}
\newcommand{\wz}{w_Z}
\newcommand{\wg}{w_{\mathrm{gain}}}
\newcommand{\wret}{w_A^{\mathrm{ret}}}
\newcommand{\wh}{w_{\mathrm{hid}}}
\newcommand{\htwo}{h_2}
\newcommand{\Bin}{\operatorname{Bin}}
\begin{document}
\lefthyphenmin=2\relax
\righthyphenmin=3\relax
\title{Work extraction from monitored quantum trajectories with a finite quantum memory}
\author{G. Baris Bagci}
\author{Ali Can G\"unhan}
\email[Corresponding author, ]{alicangunhan@mersin.edu.tr}
\affiliation{Department of Physics, Mersin University, 33343 Mersin, Turkey}

\begin{abstract}
Measuring the environment can leave a system in a pure state without revealing which state it is. We determine how much work an engine can extract from the system given the record and $N$ unmeasured copies of the joint state. For a Haar-random source with system and environment dimensions $a$ and $b$, measuring the stored environments in the same basis preserves the full work gain from correlations. The work from the system depends only on the number $k$ of stored copies that reproduce the observed record. For degenerate levels, expansion from the symmetric subspace of the $k+1$ identical systems yields $\log_2[a(k+1)/(a+k)]$ bits of work. At temperature $T$, one bit equals $k_{\mathrm{B}}T\ln 2$. At fixed $a$, a fixed positive gain below $\log_2 a$ requires order $b$ copies. Recovering all but a fixed number of bits requires order $ab$ copies as $a$ grows. For rare matches at fixed $a$, a coherent memory has at most a logarithmic advantage over a measured one if the mean state of the system, given the record and the normalized state of the other branches, is almost surely maximally mixed. A source with fixed relative phases attains this scaling. These gains assume a known basis and memory restoration on average over sources. Exact restoration for every source precludes positive Haar-averaged work for a cyclic engine with a finite bath. Our protocol approaches full extraction with vanishing disturbance for every source as $N\to\infty$. A secret, independently drawn Haar basis leaves a deficit equal to the mean entanglement entropy even with unlimited memory.
\end{abstract}
\maketitle

\section{Introduction}\label{sec:intro}

Knowing the measurement record does not always tell an engine how to extract work. Consider a qubit left in a pure state by a measurement on its environment. If the state is known and the two energy levels are degenerate, an isothermal expansion at temperature $T$ can deliver one bit of work, $\unit$, where $k_{\mathrm B}$ is Boltzmann's constant. If all directions of the qubit remain equally likely given the record, the state available to the engine is maximally mixed. What physical resource can make the purity of this qubit useful?

In a monitored quantum system, the measurement record conditions the state along a trajectory \cite{Dalibard,Manzano}. In a many-body experiment it can identify a branch of a wave function prepared by a circuit. Entanglement transitions \cite{Li,Skinner,Fisher} and the emergence of state designs \cite{Cotler,Choi,HoChoi,IppolitiHo,MarkReview} illustrate how much of the physics of individual branches can be lost upon averaging. Feedback can convert information into work \cite{Landauer,Bennett,Sagawa,Parrondo,Goold}. For example, Garc\'ia-Pintos, Liu, and Gorshkov \cite{Garcia} use continuous feedback to extract energy supplied by the measurement. Our work balance starts at the end of the monitored run, once the record and the conditional system are available.

The work available at that point depends on which correlations the engine can use. Yada, Yoshioka, and Sagawa \cite{Yada} showed that typical Haar-random many-body pure states yield no extensive work under local operations and classical communication. Here the engine can act jointly on the system and a quantum memory. Such a memory can reduce the cost of erasure and supply work through correlations \cite{delRio,Funo,Ren,Bera}. Our memory holds copies of the unmeasured joint state.

Du, Cheng, Zhao, Ma, and Yuan \cite{Du} studied the related problem of cloning a projected ensemble. Given copies of an unknown purification, the protocol must generate a record with its original probability and produce two copies of the corresponding conditional state. For small constant error, the required number of input copies grows at least exponentially with the number of measured qubits, even on average over Haar-random purifications. Their lower bound for estimating nonlinear properties of the projected ensemble holds in the worst case over sources and observables. In the work problem the experiment has already supplied the record and one conditional system. The engine can consume correlations between this system and the memory without producing a second copy.

For a Haar source, measuring the stored environments in the same basis as the fresh one preserves the entire work gain from correlations. The stored counts help predict the fresh record. Once that record is given, only the matching systems contribute to the trajectory work. The first match rules out the antisymmetric states of a pair. Successive matches impose further symmetry constraints that determine how many copies are needed to recover the first and the last bits of work.

Two sources can have identical record probabilities and conditional system states yet differ in the work they supply. Our example has equally weighted branches with states drawn independently and uniformly from a common orthonormal basis. One source has fixed relative phases. The other draws the phases independently and uniformly at the start of each block of runs. Measuring the stored environments makes the two sources indistinguishable. With a coherent memory, the advantage of fixed phases grows logarithmically as matches become rare. We bound this advantage and study how memory return, a hidden basis, and computational constraints limit extraction.

\section{Monitored system and work balance}\label{sec:model}

Let $A$ denote the system of dimension $a\ge2$ and $B$ its environment of dimension $b\ge1$. The joint dimension is $d=ab$. For $n_A$ system qubits and $n_B$ environment qubits, $a=2^{n_A}$ and $b=2^{n_B}$. A source prepares the same pure state $\ket{\psi}_{AB}$ on every run in a block. In the orthonormal basis $\{\ket z_B\}_{z=1}^b$ used to measure $B$, we write
\begin{equation}
 \ket{\psi}_{AB}=\sum_{z=1}^{b}\sqrt{p_z}\ket{\psi_z}_A\ket z_B .
 \label{eq:psi}
\end{equation}
The record $z$ occurs with probability $p_z$ and leaves $A$ in the normalized trajectory state $\ket{\psi_z}$. Terms with $p_z=0$ are omitted. We use $\psi=\prj\psi$ for the joint projector and $\psi_z=\prj{\psi_z}$ for the conditional projector. The pairs $(p_z,\psi_z)$ form the projected ensemble. Writing $z$ into a classical register $Z$ gives the joint state
\begin{equation}
 \tau_{AZ}^\psi=\sum_z p_z\,\psi_z\otimes\prj z_Z .
 \label{eq:tau}
\end{equation}

\begin{figure}[!hb]
\includegraphics[width=\columnwidth]{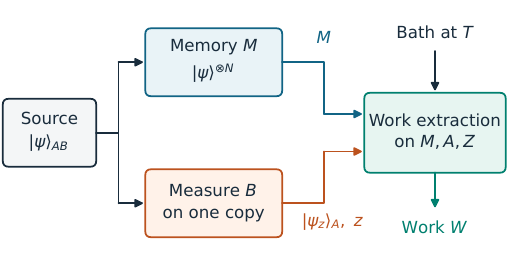}
\caption{A single draw of the source supplies both the memory and the fresh run. Measuring the fresh environment prepares the conditional state and a classical record. The engine may act jointly on all accessible registers. Preparation and monitoring take place before the work extraction.}
\label{fig:setting}
\end{figure}

The memory $M$ holds $N$ unmeasured copies of the joint state. We allow $N=0$. We denote their subsystems by $A_i,B_i$ for $1\le i\le N$. The source state is drawn once from a prior distribution $\mu$. An engine chosen independently of the draw operates on $M,A,Z$ with a bath at temperature $T>0$ and delivers mean work $W$ (Fig.~\ref{fig:setting}). For a fixed engine the mean work is linear in the input density operator. With $\E_\mu$ denoting the prior expectation, the state relevant to the average work is therefore
\begin{equation}
 \rho_{MAZ}=\E_\mu\!\left[\psi^{\otimes N}\otimes\tau_{AZ}^\psi\right].
 \label{eq:rho}
\end{equation}
Drawing a new independent state for each copy would remove the correlations studied here.

We call the Hamiltonians of the accessible registers at the beginning and end of the protocol the endpoint Hamiltonians. Unless stated otherwise, both vanish. We allow unrestricted joint control and consider the reversible limit of mean work extraction \cite{Esposito,SSP}. For isolated cyclic driving the relevant quantity is ergotropy \cite{Ergotropy,Francica,Perarnau}. Its extraction from unknown sources has been studied under coarse-grained measurements \cite{Safranek} and with a limited number of samples \cite{Chakraborty}. Here the engine can exchange heat with the bath, and we impose no guarantee on the work in a single trial \cite{Aberg,Horodecki}. Positive $W$ denotes work delivered by the engine. We measure it in bits, $w=W/(\unit)$. Throughout, $\log$ is to base two and $\ln$ is the natural logarithm.

For a density operator $\sigma$ on $d_0$ levels, the reversible work value is
\begin{equation}
 w_{\max}(\sigma)=\log d_0-S(\sigma),\qquad
 S(\sigma)=-\tr(\sigma\log\sigma),
 \label{eq:work}
\end{equation}
where $S$ is the von Neumann entropy and $\tr$ the trace. A subscript on $\rho$ indicates the retained registers, and $S(X)$ abbreviates $S(\rho_X)$ for a register $X$. For registers $X,Y$ write $S(X|Y)=S(XY)-S(Y)$ and $I(X:Y)=S(X)-S(X|Y)$. We use the same entropy notation for classical registers.

Even without a fresh run, the memory has a work value of its own. For example, two identical pure states have no weight in the antisymmetric subspace. To remove the work that each input can provide separately, define the correlation gain
\begin{align}
 \wg &\equiv w_{\max}(\rho_{MAZ})-w_{\max}(\rho_M)
 \nonumber\\[-2pt]
 &\quad -w_{\max}(\rho_{AZ})=I(M:AZ).
 \label{eq:gain}
\end{align}
The gain splits into a trajectory contribution $\wa$ and a record contribution $\wz$,
\begin{align}
 \wa&\equiv I(A:M|Z)=S(A|Z)-S(A|MZ),\nonumber\\
 \wz&\equiv I(M:Z),\qquad \wg=\wa+\wz .
 \label{eq:split}
\end{align}
Here $I(A:M|Z)$ is the conditional mutual information. The distinction is operational. Suppose first that the engine must return the joint marginal $\rho_{MZ}$. Its optimal mean work $\wret$ is
\begin{equation}
 \wret=\log a-S(A|MZ)=\log a-S(A|Z)+\wa .
 \label{eq:ret}
\end{equation}
The first two terms on the right give the work available with the record alone. If the engine need only return $\rho_M$, it can also use the record and obtain $w_{\max}(\rho_{AZ})+\wg$. Appendix~\ref{app:work} gives the work balances.

For a Haar-random source, uniformly distributed over pure states of $AB$, the average $\rho_{AZ}$ equals $\id_{AZ}/d$, where $\id_X$ is the identity on $X$. The two optima then reduce to $\wa$ and $\wg$. Resetting $A$ to a specified pure state while retaining $\rho_{MZ}$ costs $S(A|MZ)=\log a-\wa$ bits. Thus each bit recovered from the trajectory also saves one bit in erasure cost. In these statements the returned marginal is averaged over the source. We examine the stronger requirement of restoring every pure memory in Sec.~\ref{sec:individual}.

\section{Work from a repeated record}\label{sec:matching}

Imagine measuring the stored environments in the same basis as the fresh one. Denote the stored labels by $Z_i$ and let $m_z$ count how many equal $z$. The count vector is $\mathbf m=(m_1,\ldots,m_b)$. The number of matches to the fresh record is $K=m_Z$. We use $\Pr$ and $\E$ for probabilities and expectations over the source and measurements, with conditioning indicated explicitly. For a fixed source and fresh record $z$, $K$ is binomial with parameters $N$ and $p_z$. In the prior average, observing $z$ gives greater weight to sources with larger $p_z$. Thus, for an integer $0\le k\le N$ and $\E_\mu p_z>0$,
\begin{equation}
 \Pr(K=k|Z=z)=\binom Nk
 \frac{\E_\mu[p_z^{k+1}(1-p_z)^{N-k}]}{\E_\mu p_z}.
 \label{eq:law}
\end{equation}

Measuring the stored environments can destroy useful coherence. A symmetry of the source ensures that this measurement preserves the correlation gain. Suppose the source distribution is invariant under independent changes of the phases of the vectors $\ket{\psi_z}$ in Eq.~\eqref{eq:psi}. Phase averaging removes coherence between different count vectors. Within a given count vector all orderings carry the same system states up to permutation. Once an ordering is measured, the systems can be sorted and the original superposition of orderings reconstructed. This recovers the joint state with the fresh run and hence preserves both terms in Eq.~\eqref{eq:split}. The reconstruction is an information-theoretic statement. It can cost work, as we show in Sec.~\ref{sec:batch}.

For the next step assume also that, at fixed branch probabilities, the trajectory directions are independent Haar vectors. A Haar source on $AB$ has both symmetries. When $k$ stored labels match $z$, their system registers and the fresh system are $k+1$ copies of the same unknown pure state. For any nonnegative integer $j$, let $D_j(a)$ be the dimension of the symmetric subspace of $j$ copies of an $a$-level system. It is
\begin{equation}
 D_j(a)=\binom{a+j-1}{j}.
 \label{eq:dimension}
\end{equation}
Counting the possible occupations of $a$ levels gives this dimension. The Haar average of the $j$ copies is uniform on their symmetric subspace.

\begin{figure}[!hb]
\includegraphics[width=\columnwidth]{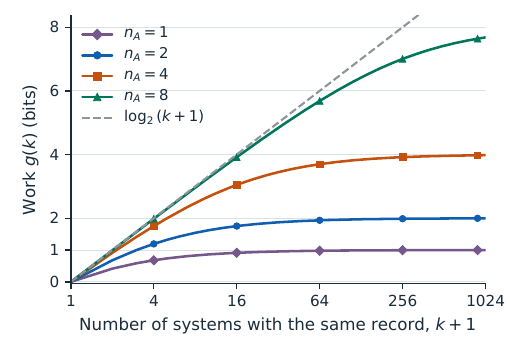}
\caption{Work per fresh system, Eq.~\eqref{eq:g}, for $n_A=1,2,4,8$ system qubits ($a=2^{n_A}$). The horizontal axis counts the $k$ matches and the fresh system. Blue circles, orange squares, and green triangles denote $n_A=2,4,8$, respectively, here and in Fig.~\ref{fig:bounds}. The dashed gray line is $\log(k+1)$, the limit at fixed $k$ as $a$ grows.}
\label{fig:matches}
\end{figure}

The thermodynamic step is an isothermal expansion. Initially the compatible states of the matching systems and the fresh system span $D_{k+1}(a)$ levels. At the end, the $k$ stored systems still occupy their symmetric space while the fresh one can occupy any of its $a$ levels. The work gained in this expansion (Fig.~\ref{fig:matches}) is
\begin{equation}
 g(k)\equiv\log\frac{aD_k(a)}{D_{k+1}(a)}
       =\log\frac{a(k+1)}{a+k}.
 \label{eq:g}
\end{equation}
The erasure cost of $j$ copies of a Haar-random pure state is $C_j(a)\equiv\log D_j(a)$ bits, with $C_0(a)=0$. Zhao, Zhang, and Preskill give this result for qubit registers in Eq.~(6) of Ref.~\cite{Zhao}. In our mean-work setting the cost follows from the von Neumann entropy of the averaged state. Its $D_j(a)$ nonzero eigenvalues are equal. Thus Eq.~\eqref{eq:g} reads
\[
 g(k)=\log a-\bigl[C_{k+1}(a)-C_k(a)\bigr].
\]
The increment is the cost of erasing the fresh system while retaining the $k$ matches on average. The gain is the saving relative to erasing it alone.

For $k=0$ there is no gain. For $k=1$ the initial state is uniform over the $a(a+1)/2$ symmetric states of a pair. Allowing the pair to occupy all $a^2$ levels yields $\log[2a/(a+1)]$ bits. For a qubit the expansion is from the triplet to the full four-dimensional space. This gives $\log(4/3)$ bits, even without a classical estimate of the qubit direction. At fixed $k>0$, $g(k)$ approaches the dashed gray line $\log(k+1)$ in Fig.~\ref{fig:matches} from below as $a$ increases. At fixed $a$, the gain saturates at $\log a$ as $k$ grows.

For a given record and count vector, the unmatched systems are independent of the fresh direction. Their entropies cancel from the trajectory contribution. The count vector still carries information about which record will occur. Thus
\begin{equation}
 \wa=\E g(K),\qquad \wz=I(\mathbf m:Z).
 \label{eq:struct}
\end{equation}
Appendix~\ref{app:sym} gives the proof. The engine can implement the expansion conditioned on the counts without resolving the ordering. Coherent access to the stored environments gives no extra correlation gain for these priors. The expansion still allows joint operations on the system registers.

To calculate the match probabilities for a Haar source, normalize a vector of independent complex Gaussian amplitudes on $AB$. Before normalization the squared norms of its $b$ blocks of $a$ amplitudes are independent gamma variables of shape $a$ \cite{ZS}. The branch probabilities therefore have a Dirichlet distribution with all parameters equal to $a$. Observing $z$ weights this density by $p_z$, increasing the parameter of that branch by one \cite{Mosimann}. For $b>1$ its posterior weight has a beta distribution with parameters $a+1$ and $d-a$.

Haar invariance under permutations of the records makes the law in Eq.~\eqref{eq:law} independent of $z$. Thus $\Pr(K=k|Z=z)=\Pr(K=k)$. Writing $(u)_j=\prod_{i=0}^{j-1}(u+i)$ for the rising factorial, with $(u)_0=1$, we obtain the beta-binomial law
\begin{align}
 \Pr(K=k)&=\binom Nk\frac{(a+1)_k(d-a)_{N-k}}{(d+1)_N},
 \label{eq:bb}\\
 \bar K&\equiv\E K=\frac{N(a+1)}{d+1}.\nonumber
\end{align}
Equation~\eqref{eq:bb} also holds for $b=1$. Then $(d-a)_{N-k}=(0)_{N-k}$ vanishes for $k<N$, so $K=N$ with certainty. The record then carries no information and all the work comes from the trajectory. For $a=2$ the input consists of identical copies of an unknown pure qubit. With sequential access to such copies, Lumbreras \textit{et al.}~\cite{Lumbreras} obtained a polylogarithmic upper bound on dissipation. We evaluate the collective work deficit in Sec.~\ref{sec:batch}.

For general $b$, the probability of observing $z$ after counting the memory records is $(a+m_z)/(d+N)$. Before counting, it is $1/b$. Averaging the logarithm of their ratio gives the record contribution. Together with Eq.~\eqref{eq:g}, this yields
\begin{align}
 \wa&=\E\log\frac{a(K+1)}{a+K},\label{eq:wa}\\
 \wz&=\E\log\frac{1+K/a}{1+N/d},\label{eq:wz}\\
 \wg&=\E\log(K+1)-\log(1+N/d).\label{eq:total}
\end{align}
All three expressions are finite sums. For one stored copy, the only possible match has probability $(a+1)/(d+1)$. If the system and environment are both qubits, the trajectory supplies $\tfrac35\log(4/3)$ bits and the total is $\tfrac35-\log(5/4)$ bits. The difference is the work obtained by using the correlations of the record itself.

\section{From the first match to saturation}\label{sec:scales}

\begin{figure}[!hb]
\includegraphics[width=\columnwidth]{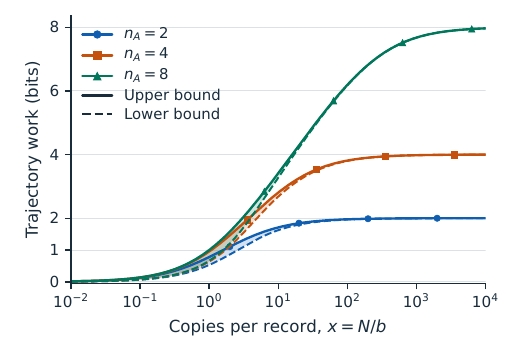}
\caption{Bounds on the mean trajectory work for $n_A=2,4,8$ system qubits (blue, orange, and green, respectively), with $a=2^{n_A}$. The shaded regions lie between the two sides of Eq.~\eqref{eq:bounds} for $b\to\infty$ at fixed $x$. In this limit $\bar K=(1+1/a)x$ and $\eta_N$ tends to $[1-(1+x/a)^{-a}]/x$. The largest separation occurs near the first match for all three system sizes.}
\label{fig:bounds}
\end{figure}

We now determine the memory size needed to recover a prescribed amount of work. The relevant parameters are the number of copies per possible record, $x=N/b$, and the system dimension $a$. Two elementary averages suffice to identify the relevant scales. The first is $\bar K$ in Eq.~\eqref{eq:bb}. The second is the reciprocal moment
\begin{equation}
 \eta_N\equiv\E\frac{1}{K+1}
 =\frac{b}{N+1}\left[1-\frac{(d-a)_{N+1}}{(d)_{N+1}}\right].
 \label{eq:reciprocal}
\end{equation}
The missing work is $\log a-\wa=\E\log[1+(a-1)/(K+1)]$. Concavity of the logarithm bounds this deficit from above. Concavity of $g$, extended to nonnegative real arguments, bounds the work itself from above. Hence
\begin{align}
 \log\frac{a}{1+(a-1)\eta_N}
   &\le\wa\le g(\bar K),\label{eq:bounds}\\
 \wg&\le\log\frac{1+\bar K}{1+N/d}.\label{eq:totalbound}
\end{align}
At fixed $a$, Eq.~\eqref{eq:bounds} sets the scale for any fixed target strictly between zero and $\log a$. The upper bound tends to zero when $N/b$ tends to zero. Since $\eta_N\le b/(N+1)$, the lower bound reaches the target once $N$ is a sufficiently large constant multiple of $b$. In Fig.~\ref{fig:bounds} the bands are widest when the first few matches occur, at $x$ of order unity. The bounds nearly coincide both when matches are rare and near saturation. In particular, the crossover at $x$ of order $a$ becomes sharply resolved as $a$ grows. Appendix~\ref{app:scales} derives the limiting forms below.

When $x\ll1$, most runs have no match. The probability of one match is $\bar K$ up to terms of order $x^2$. The mean work in this regime is therefore
\begin{align}
 \wa&=g(1)\bar K+O(x^2),\nonumber\\
 \wg&=\bar K-\frac{N}{d\ln 2}+O(x^2).
 \label{eq:small}
\end{align}
We use $O$ for an upper bound up to a constant in the indicated limit. For large $a$ the first match is worth nearly one bit. The small mean work then reflects how rarely the record repeats.

Once many matches are available, the dimension of $A$ begins to matter. For $1\ll x\ll a$ the two sides of Eq.~\eqref{eq:bounds} give
\begin{equation}
 \wa=\log x+O(1/x+x/a).
 \label{eq:mid}
\end{equation}
Each doubling of the memory supplies approximately one more bit. In particular, as $a$ grows, half of the full work is reached at $N\sim b\sqrt a$, where $\sim$ denotes asymptotic equality. A qubit has no extended logarithmic regime.

The last bits have a different cost. Let $a$ grow with $N/(ab)\to c$ for a fixed $c>0$. The upper and lower bounds on the deficit have the same limit,
\begin{equation}
 \log a-\wa\longrightarrow \log(1+1/c).
 \label{eq:crossover}
\end{equation}
In particular, $N=ab$ leaves one bit unrecovered in this limit. To leave a fixed deficit of $\delta>0$ bits, the required number of copies is asymptotic to $ab/(2^\delta-1)$. For $x\gg a$, including finite $a$, the residual erasure cost is
\begin{equation}
 \log a-\wa=\frac{a-1}{x\ln2}+O(a^2/x^2).
 \label{eq:late}
\end{equation}
For $b>1$ the total gain can exceed $\log a$. Even when $A$ yields nearly all its work, the memory still carries information about the next record. Define the harmonic numbers $\mathcal H_j=\sum_{i=1}^j1/i$, with $\mathcal H_0=0$. At fixed $a,b$ we find
\begin{equation}
 \lim_{N\to\infty}\wz
 =\frac{\ln b+\mathcal H_a-\mathcal H_d}{\ln2}.
 \label{eq:record}
\end{equation}

\section{Repeated monitoring and replication}\label{sec:batch}

The systems and records of earlier runs can serve as memory for a later run. Measuring the stored environments preserves their correlation gain for that run, but it can reduce the work available from the collection as a whole. We can calculate this loss by counting the possible orderings of the records.

Consider $t\ge1$ copies of the same Haar-random source. Let $Z^t=(Z_1,\ldots,Z_t)$ be the sequence of records and $\nu_z$ the number of occurrences of $z$. Before monitoring, the work $w_t^{\rm pre}$ is the full work $t\log d$ less the erasure cost $C_t(d)$ of the joint copies \cite{Zhao}. After monitoring, the engine must account for the entropy of the record sequence. For a given sequence, the systems in each group of equal records are copies of a common Haar state. Different groups have independent directions. Writing $w_t^{\rm mon}$ for the work after monitoring, we obtain
\begin{align}
 w_t^{\rm pre}&=t\log d-C_t(d)\nonumber\\
  &=\log(t!)-\log\frac{(d)_t}{d^t},\nonumber\\
 w_t^{\rm mon}&=t\log d-S(Z^t)-\E\sum_z C_{\nu_z}(a)\nonumber\\
  &=\E\sum_z\log(\nu_z!)-\log\frac{(d)_t}{d^t}.
 \label{eq:batch}
\end{align}
Averaging the probability of one ordered sequence over the source gives $[\prod_z(a)_{\nu_z}]/(d)_t$. Since $D_j(a)=(a)_j/j!$, the rising factorials in the numerator cancel those in the erasure costs. Equivalently, one can sum Eq.~\eqref{eq:total} with each earlier run serving as memory for the next. The successive occurrences of $z$ then contribute $\log(\nu_z!)$ in total to the first term. The work lost upon monitoring is
\begin{equation}
 w_t^{\rm pre}-w_t^{\rm mon}
  =\E\log\frac{t!}{\prod_z\nu_z!}.
 \label{eq:loss}
\end{equation}
The ratio counts the possible orderings of the records at fixed counts. Monitoring loses the work associated with coherence among these orderings. This loss concerns the retained registers alone. It excludes any further costs incurred inside the detector.

For $b=1$ there is only one ordering and monitoring costs no work. In this case Eq.~\eqref{eq:g} telescopes to give
\[
 \sum_{k=0}^{t-1}g(k)=t\log a-C_t(a).
\]
The collective deficit relative to a known pure state is exactly $\log(t+1)$ bits for $t$ qubits. The average over the unknown common direction populates $t+1$ symmetric levels equally. The logarithmic deficit assumes joint control of all $t$ qubits, whereas the bound in Ref.~\cite{Lumbreras} applies to sequential processing.

When many records are possible and $t\ll b$, summing Eq.~\eqref{eq:small} gives
\begin{equation}
 w_t^{\rm mon}=\binom t2
 \left(\frac{a+1}{d+1}-\frac{1}{d\ln2}\right)
 +O(t^3/b^2).
 \label{eq:sparsebatch}
\end{equation}
Two runs agree with probability $(a+1)/(d+1)$. For $t$ of order $\sqrt b$ the expected number of such pairs is already of order unity. The expected number of matches to a \emph{specified fresh record} reaches order unity only for $N$ of order $b$.

The distinction between an arbitrary repetition and a match to the fresh record also matters for reproducing a trajectory. Suppose the fresh $A$ is withheld and the engine receives only $M$ and $Z$. Let $F_{\max}$ be the largest mean overlap of the output state with the pure target $\psi_Z$. For independent Haar directions at fixed branch probabilities and randomized branch phases, the result is
\begin{equation}
 F_{\max}=1-(1-1/a)\Pr(K=0).
 \label{eq:fid}
\end{equation}
The recovery argument of Appendix~\ref{app:sym} permits measuring all stored labels even for this task. A match provides a perfect output. With no match the target is independent of the measured memory and averages to $\id_A/a$, giving overlap $1/a$. In the Haar case $\Pr(K=0)=(d-a)_N/(d+1)_N$. Thus an improvement over random guessing by a fixed positive amount requires order $b$ copies. This task differs from duplicating an unknown input \cite{Wootters,Werner} and from producing a pair with a correctly distributed record \cite{Du}. Selecting an arbitrary repeated record in a batch can bias its distribution.

\section{Conditions for memory return}\label{sec:individual}

The preceding work values are averages over possible sources. To see what an individual experiment can yield, fix $\psi$ in Eq.~\eqref{eq:psi} and let $p=(p_1,\ldots,p_b)$ be its probability vector. Use the same expansion protocol for every source. The engine first removes coherence between count sectors. In each sector it randomizes the matching systems and the fresh system over their common symmetric subspace. With the Hamiltonian set to zero, this step costs no work. The engine then performs the expansion in Eq.~\eqref{eq:g}. The conditional mean work is the same for every initial vector in the occupied subspace. The protocol extracts no work from $Z$.

Write $\Bin(N,u)$ for the distribution of the number of successes in $N$ independent trials of success probability $u$. The mean work for the fixed source is
\begin{equation}
 G_N(p)=\sum_z p_z\,\E_{\Bin(N,p_z)}g(K),
 \label{eq:fixed}
\end{equation}
where the subscript specifies the distribution of $K$. Both extreme values can be attained,
\begin{equation}
 \E_{\Bin(N,1/b)}g(K)\le G_N(p)\le g(N).
 \label{eq:minimax}
\end{equation}
The work is smallest when all records are equally probable. If one record is certain, every stored system is useful. Appendix~\ref{app:scales} proves this ordering and bounds the fluctuations of the mean work from source to source.

This lower bound is optimal under a specific return condition. For each fixed $p$, require the engine to return $\rho_{MZ}$ after averaging over independent Haar directions and branch phases. No fixed engine can do better in its worst case than it does on average for uniform $p$. Equation~\eqref{eq:struct} gives that ensemble's optimum, and the expansion protocol attains it in the worst case. The memory of an individual source can change during the expansion.

Suppose instead that the memory must be returned exactly in $\psi^{\otimes N}$ for every pure $\psi$. Consider a cyclic unitary drive on the registers and a finite bath initially in a full-rank Gibbs state, with no additional resources. In this model the optimal Haar-averaged work is zero. Unitarity and exact return force the action on the remaining registers and bath to be reproducible by a single drive that has no memory. On average that drive acts on a thermal state, which cannot supply work in a cycle \cite{Pusz}. The proof in Appendix~\ref{app:work} uses the overlap of possible memory states, closely related to the restriction on programming quantum operations with nonorthogonal states \cite{Nielsen}. This is why restoration of the ensemble average and exact restoration of the unknown pure input lead to different second-law bounds.

Does a small error in returning the memory also preclude work extraction? Return errors deserve care because a large auxiliary system can absorb appreciable entropy while changing little in trace distance \cite{Ng,Lipka}. We therefore keep the requirement that the Haar-averaged $\rho_{MZ}$ be returned exactly. In addition, we bound the change in the whole memory for every source. Write $d_{\rm tr}(\sigma,\omega)=\tfrac12\|\sigma-\omega\|_1$ for trace distance between states $\sigma,\omega$, where $\|\cdot\|_1$ is the sum of singular values. Denote the final state of $MZ$ for a fixed source by $\rho_{MZ}^{\rm out}(\psi)$ and its initial record state by $\tau_Z^\psi=\tr_A\tau_{AZ}^\psi$, where $\tr_A$ traces out $A$.

A single protocol achieves the following bounds. Define $\alpha_N=(a-1)b/(N+1)$. For every pure source,
\begin{equation}
 d_{\rm tr}\!\left(\rho_{MZ}^{\rm out}(\psi),
 \psi^{\otimes N}\otimes\tau_Z^\psi\right)\le2\sqrt{\alpha_N}.
 \label{eq:dist}
\end{equation}
Trace distance is at most one. Equation~\eqref{eq:dist} therefore improves on the trivial bound only for $\alpha_N<1/4$, or $N+1>4(a-1)b$. Because $Z$ is retained, the distance averages the conditional disturbances with weights $p_z$. An exceptionally rare record may still have a large conditional disturbance. For $\alpha_N<1-1/a$ the protocol gives a mean work $w(\psi)$ for that source satisfying
\begin{equation}
 w(\psi)\ge\log a-\htwo(\alpha_N)-\alpha_N\log(a-1)
 \label{eq:gentle}
\end{equation}
in the reversible limit. Here $\htwo(u)=-u\log u-(1-u)\log(1-u)$ is the binary entropy with $0\log0=0$.

The operation uses a known reference level of the system. In a symmetric state of the matching systems, it transfers one occupation of this level to the fresh system whenever that occupation is available. Moving a single occupation changes a large group of identical systems only slightly for a typical choice of reference. The transfer is coherent across the possible record counts. Randomizing the reference and undoing the rotation on the memory restores its ensemble average. Appendix~\ref{app:sym} gives the construction and the work balance.

Thus at fixed $a,b$ the mean work can tend to $\log a$ while the disturbance tends to zero uniformly over sources. For a supply of unknown states, one can ask how much work is guaranteed over a set of possible inputs \cite{WatanabeBox} or whether a single protocol attains the asymptotic work rate of each input \cite{Watanabe}. Here the work comes from one fresh system and the averaged memory is restored. The protocol permits a nonzero error at each finite $N$, even though that error vanishes in the limit.

\section{Information in the record and feedback}\label{sec:basis}

The matching protocol uses the record twice. It identifies the fresh branch and tells the engine which stored systems to use. For a Haar source, every measurement basis chosen independently of the source gives the same work provided the engine knows the basis. The engine can then measure the stored environments in that same basis.

Suppose instead that the detector draws the basis independently from Haar measure and reports only the record $z$. The rank-one projector associated with each $z$ averages to $\id_B/b$. Thus $Z$ is uniform and independent of $MA$. Write $\rho_A^\psi=\tr_B\psi$ for the reduced state obtained by tracing out $B$. The engine now has access to the joint state
\begin{equation}
 J_{MA}=\E_\mu\!\left[\psi^{\otimes N}\otimes\rho_A^\psi\right].
 \label{eq:J}
\end{equation}
Let $\wh$ denote the gain in this setting. Since $\wz=0$, the trajectory and total gains coincide. A calculation of the purity in Appendix~\ref{app:hidden} gives
\begin{align}
 \wh&=\log[aD_N(d)]-S(J_{MA})\nonumber\\
 &\le\log\left[1+\frac{N(a^2-1)}{(d+1)(d+N)}\right].
 \label{eq:hid}
\end{align}
For a fixed system dimension the gain is at most of order $1/b$, however many copies are stored.

With sufficiently many copies, the engine can determine $\rho_A^\psi$ to arbitrary accuracy. The entropy of this state is the entanglement entropy of the source. We show in Appendix~\ref{app:hidden} that this entropy accounts for all the missing work,
\begin{equation}
 \lim_{N\to\infty}\wh=\log a-\E_\mu S(\rho_A^\psi).
 \label{eq:page}
\end{equation}
Here $a,b$ are fixed. For two qubits the mean entropy is $1/(3\ln 2)$ bits by Page's formula \cite{Page,Sen}. Even with unlimited memory, hiding the basis therefore reduces the trajectory work by $1/(3\ln 2)$ bits compared with a public basis.

For any $N$, $\wh$ is also the largest guaranteed mean work if the basis is fixed but unknown and no previous measurements in it are available. We require return of the averaged $M$ for every basis. Ignoring $Z$ leaves Eq.~\eqref{eq:J} for every choice. Conversely, the worst-basis mean of any such protocol cannot exceed its mean over Haar bases. The two bounds agree. This argument assumes that the basis is chosen independently of the memory.

We next restore access to the measurement basis and change the source. Even if the trajectories are correlated, $k$ matches still identify $k+1$ identical systems. For any prior the work with return of the averaged $MZ$ satisfies
\begin{equation}
 \wret\ge \E g(K).
 \label{eq:any}
\end{equation}
Here $K$ follows Eq.~\eqref{eq:law}, averaged over the fresh record. The bound includes the work available with the record alone. It need not hold for the correlation term $\wa$ by itself. For example, a known pure source has $\wa=0$. Appendix~\ref{app:sym} gives the proof and a quantitative condition under which the Haar results extend to approximate state designs.

A simple circuit shows how a memory can supply work even in the absence of a match. Consider a qubit with basis $\ket0,\ket1$, excitation probability $0\le r\le1$, and a phase $\theta$ drawn uniformly on $[0,2\pi)$, common to all copies. Prepare the environment in an equal superposition and use it to control known diagonal qubit rotations $U_z$. Denote the initial qubit by $\ket{\phi_\theta}$ and the joint output by $\ket{\Psi(\theta)}$. Thus
\begin{align}
 \ket{\phi_\theta}&=\sqrt{1-r}\ket0+e^{i\theta}\sqrt r\ket1,\nonumber\\
 \ket{\Psi(\theta)}&=b^{-1/2}\sum_z U_z\ket{\phi_\theta}\ket z .
 \label{eq:phase}
\end{align}
The engine can undo the rotation on the fresh system using $Z$ and undo all the controlled rotations on the memory. Every stored qubit then carries the same phase as the fresh one.

Averaging $j$ qubits over $\theta$ removes coherence between different excitation numbers. Each sector contains a single occupied symmetric vector. Its weight is the probability of that excitation number under $\Bin(j,r)$, so the nonzero binomial weights are the eigenvalues of the averaged state. Write $\mathcal B_j(r)$ for their Shannon entropy in bits, with $\mathcal B_0(r)=0$ and $\mathcal B_1(r)=\htwo(r)$. Including the fresh qubit changes the entropy from $\mathcal B_N(r)$ to $\mathcal B_{N+1}(r)$. Hence $S(A|MZ)=\mathcal B_{N+1}(r)-\mathcal B_N(r)$ and
\begin{equation}
 \wa=\htwo(r)+\mathcal B_N(r)-\mathcal B_{N+1}(r),\qquad \wz=0.
 \label{eq:thermal}
\end{equation}
For $r=1/2$, the probabilities of zero, one, and two excitations in a pair are $1/4,1/2,1/4$. A single stored qubit therefore yields $1/2$ bit for every $b$. This work remains available when the two records differ.

The example also separates the role of correlations from that of a thermal marginal, a distinction of interest in studies of thermalization \cite{Mark}. Give the qubit the Hamiltonian $H_A=E_1\prj1$ with gap $E_1>0$ and take $r=(1+e^{E_1/(\kb)})^{-1}$. The mean qubit state is then Gibbs. For noninteracting endpoint Hamiltonians the local energy contributions cancel in the work difference in Eq.~\eqref{eq:gain}. Equation~\eqref{eq:thermal} still gives that excess in bits. Absolute work and erasure costs must include the changes in local energy.

Relative phases in the environment can themselves carry useful information. For one stored copy consider the equiprobable sources $\ket0_A\ket+_B$ and $\ket+_A\ket-_B$, where $\ket{\pm}=(\ket0\pm\ket1)/\sqrt2$. Measure the fresh $B$ in the $\ket0,\ket1$ basis. The stored environment distinguishes the sources perfectly until it too is measured in this basis. The equal mixture of $j$ copies of $\ket0$ or $\ket+$ has entropy $s_j=\htwo[(1+2^{-j/2})/2]$, since the overlap is $2^{-j/2}$. Hence $\wa$ falls from $s_1$ to $2s_1-s_2$ upon measuring the memory. The loss $s_2-s_1>0$ explains the need for the phase assumption in Sec.~\ref{sec:matching}.

Appendix~\ref{app:coherence} treats the copy scale and the role of coherence beyond Haar sources. Suppose the fresh system averages to $\id_A/a$ even given the record and a description of the normalized state of the other branches [Eq.~\eqref{eq:predictability}]. At fixed $a$ and small $\bar K$, $\wa$ is at most $s_{\rm occ}(a,\bar K)=\bar K\log(1/\bar K)+O(\bar K)$ [Eq.~\eqref{eq:occupation}]. After measuring the stored environments, the work is at most $\bar K\log(ae)$ [Eq.~\eqref{eq:hit}], where $e$ is the base of natural logarithms. The source with fixed relative phases introduced in Sec.~\ref{sec:intro} attains both orders [Eq.~\eqref{eq:fixedphases}]. For a qubit and one stored copy, the engine extracts about $(\log b)/(2b)$ bits at large $b$, compared with $1/b$ bits after measurement.

Knowing which operation to perform also matters. In Eq.~\eqref{eq:phase} the record tells the engine which rotation to undo. Now suppose the entire source circuit is known. Then $I(M:AZ)=0$, and the work available from a conditional pure qubit is the single bit $\log a-S(A|Z)$ in Eq.~\eqref{eq:ret}. Du \textit{et al.}~\cite{Du} asked how their hardness results relate to thermodynamics. Their Theorem~3 addresses computation time even when a preparation circuit is known. Here the difficulty lies in computing the feedback operation from the record, even when the source circuit is easy to run \cite{Zhao,Munson}.

To see why, assume that there are permutations of bit strings that can be evaluated efficiently but are hard for a quantum computer to invert on random inputs. Appendix~\ref{app:comp} constructs a public circuit in which the record contains the image of a string and specifies a subset of its bit positions. The qubit stores the parity of the original bits in that subset. An unrestricted engine can invert the permutation, compute the parity, flip the qubit to $\ket0$ when necessary, and reverse the computation. Expansion then yields one bit without changing the record or any memory copy.

For the efficient engines specified in Appendix~\ref{app:comp}, the mean work is at most negligible in the string length, even with polynomially many copies. An engine extracting appreciable work would distinguish the conditional bit from a fair coin. A fair coin would supply a thermal input, from which no work is available if the pure memory is restored. This conclusion requires an efficient simulation of the whole engine, a bounded work readout, and a test of memory return. The copy requirements derived for a Haar source, by comparison, apply even with unrestricted computational power.

\section{Discussion}

A measurement record identifies a branch of the wave function without necessarily revealing its state. For a Haar source only the $k$ matching copies contribute to the trajectory work. They share a symmetric subspace with the fresh system. The erasure cost of identical copies \cite{Zhao} then gives a saving of $\log[a(k+1)/(a+k)]$ bits relative to erasing the fresh system alone. For a qubit and one match the only excluded state is the singlet. The engine uses this constraint without estimating the qubit state. For approximate global designs, Eq.~\eqref{eq:continuity} bounds the error in this counting rule in terms of the moment of order $N+1$.

For a Haar source, measuring the stored environments in the known basis does not reduce the work gain from correlations. It preserves both the trajectory contribution and the information that the counts carry about the fresh record [Eq.~\eqref{eq:struct}]. Monitoring can still reduce the work value of the memory itself by removing coherence between orderings of the records [Eq.~\eqref{eq:loss}].

The number of copies required depends on which record must recur. In a batch, pairs of equal records begin to appear after order $\sqrt b$ runs. Matching a specified record with appreciable probability takes order $b$ copies. At fixed $a$ this is also the scale for a fixed positive gain. Recovering all but a fixed number of bits takes order $ab$ copies as $a$ grows.

Du \textit{et al.}~\cite{Du} proved that cloning a projected ensemble to small constant error requires at least $2^{\kappa n_B}$ copies for some constant $\kappa>0$ and sufficiently large $n_B$, even on average over Haar-random purifications. Our engine receives the record and one conditional system. It need never produce a second copy, yet it still needs order $b$ copies to find a match to that branch. Methods that infer entanglement without selecting a branch \cite{IppolitiK,Garratt} address a different task.

The work also depends on what the engine must return and what it knows. Restoring the memory on average over sources allows the gains above. Exact return for each source forces the optimal Haar-averaged work to vanish in the cyclic finite-bath model. The protocol of Sec.~\ref{sec:individual} approaches $\log a$ bits with vanishing disturbance for every source. A secret, independently drawn Haar basis leaves a deficit equal to the mean entanglement entropy even with unlimited memory [Eq.~\eqref{eq:page}]. In the circuit of Sec.~\ref{sec:basis} the record fixes the qubit state, yet computing the feedback is hard. Assuming a quantum-secure one-way permutation, the efficient engines of Appendix~\ref{app:comp} extract at most negligible mean work.

Correlations between branches can make other records useful. In Eq.~\eqref{eq:thermal} all branches share an unknown phase, so undoing the known rotations brings qubits with different records to the same state. The order-$b$ copy scale extends beyond global designs. Suppose two runs agree with probability of order $1/b$. At fixed $a$, a fixed positive gain still requires order $b$ copies if the mean entropy deficit of the fresh system given the record and the normalized state of the other branches vanishes as $b$ grows [Appendix~\ref{app:coherence}].

For memories well below this scale, coherence can change the work. When the entropy deficit is zero, the gain after measuring the stored environments lies between two positive multiples of the probability of at least one match. Both multiples depend only on the system dimension. The ratio of coherent to measured gain grows at most logarithmically in the inverse of this probability [Eq.~\eqref{eq:hit}]. The source with fixed relative phases attains this growth. As matches become rare, its coherent gain in Eq.~\eqref{eq:coherentlimit} approaches a fraction $1-1/a$ of the upper bound in Eq.~\eqref{eq:occupation}. Drawing the phases independently and uniformly once per block removes the logarithmic advantage without changing the copy scale.

Three questions remain open. The first is the optimal trade-off between work and disturbance at fixed $N$, for which Eqs.~\eqref{eq:dist} and \eqref{eq:gentle} give one achievable pair of bounds. The second is how much net work can be gained by probing the memory before choosing the detector basis, accounting for the cost and disturbance of the probe. The third is which properties of typical trajectories in local monitored circuits suffice to guarantee both copy scales.

\section*{AI Use Disclosure}
Both Anthropic Claude (GPT-6.3 Astra) and OpenAI ChatGPT (GPT-6) assisted with the checks of the analytical results, preparing figures, and editing the manuscript.
\appendix

\section{Work balance and memory return}\label{app:work}

For a change from a state $\sigma$ to $\sigma'$ at zero endpoint Hamiltonians, the second law bounds the delivered work in bits by $S(\sigma')-S(\sigma)$. With a thermal bath initially independent of the registers, this follows from conservation of total entropy under unitary evolution and the Gibbs variational principle. The bath entropy decrease in bits is at least its mean energy loss divided by $\unit$, and at most the entropy increase of the registers.

To attain the bound for full-rank states, change the Hamiltonian suddenly from zero to $H_\sigma=-\kb\ln\sigma$. The state is then Gibbs with partition function one. Change quasistatically to $H_{\sigma'}=-\kb\ln\sigma'$ in contact with the bath, then switch suddenly to zero. The quasistatic step has zero free energy change. The switches cost $S(\sigma)$ and yield $S(\sigma')$, respectively, in work bits. Unoccupied levels can be lifted to arbitrarily high energies. Singular states and the work of a perfect reset are understood in this reversible limit.

At fixed $\rho_{MZ}$, subadditivity bounds the final entropy by $S(MZ)+\log a$, attained at $\rho_{MZ}\otimes\id_A/a$. Subtracting $S(MAZ)$ gives Eq.~\eqref{eq:ret}. Returning only $\rho_M$ allows $\rho_M\otimes\id_{AZ}/d$. A pure reset of $A$ leaves a product with $\rho_{MZ}$, so the work cost is $S(A|MZ)$. All these transformations can be designed for the averaged input. The randomization in Sec.~\ref{sec:individual} can be implemented by a swap with a maximally mixed ancillary system of the same dimension as the occupied subspace. Both Hamiltonians vanish during this swap.

For exact return on each source, let $R$ be a finite bath with eigenbasis $\{\ket j_R\}$ of its Hamiltonian and let $\mathcal U$ be the cyclic drive on $MAZR$. All thermal weights are positive. A pure output marginal of $M$ is an extreme point of the state space, so every input term of nonzero weight must give that same marginal. Thus for some unit vector $\ket{e_{\psi,z,j}}$ of $AZR$,
\begin{equation}
 \mathcal U\big(\ket\psi^{\otimes N}\ket{\psi_z,z,j}\big)
 =\ket\psi^{\otimes N}\ket{e_{\psi,z,j}} .
 \label{eq:exact}
\end{equation}
Here a comma separates tensor factors. Compare with another source $\ket\phi$ with a possible record $y$ and bath index $j'$. If $\langle\psi|\phi\rangle\ne0$, preservation of inner products cancels the memory overlap and gives
\begin{equation}
 \langle e_{\psi,z,j}|e_{\phi,y,j'}\rangle
 =\langle\psi_z|\phi_y\rangle\,\delta_{zy}\delta_{jj'},
 \label{eq:gram}
\end{equation}
where the two deltas are Kronecker symbols. If the sources are orthogonal, replace $\ket\phi$ by $(\ket\phi+t\ket\psi)/\sqrt{1+t^2}$ for real $t\ne0$. For sufficiently small $t$ the weight of record $y$ remains positive. The normalized branch vector then depends continuously on $t$, as does the residual vector obtained by contracting Eq.~\eqref{eq:exact} with the corresponding memory bra. Taking $t\to0$ proves Eq.~\eqref{eq:gram} also for orthogonal sources.

The inputs $\ket{\psi_z,z,j}$ span $AZR$ since any system vector can occur with any record in a product source. Equation~\eqref{eq:gram} therefore defines one unitary on $AZR$ that maps every input to its residual vector. It gives the same bath output as $\mathcal U$ without using $M$. Averaging over the Haar source leaves this unitary acting on $\id_{AZ}/d$ times the bath Gibbs state. The product is Gibbs for the endpoint Hamiltonian and hence passive. Its mean energy cannot decrease. The zero bound is attained by doing nothing and persists in limits of drives satisfying exact return at every stage.

\section{Symmetry and recovery of the memory}\label{app:sym}

For $j$ copies of a $d_0$-level system, let $\Pi_j(d_0)$ project onto the symmetric subspace $\sym^j(\C^{d_0})$, where $\C$ denotes the complex numbers. Its dimension is $D_j(d_0)$ from Eq.~\eqref{eq:dimension}. Write $\pi_j(d_0)=\Pi_j(d_0)/D_j(d_0)$ and take the order-zero space to be one dimensional. The Haar average of $j$ copies of a pure state is $\pi_j(d_0)$, since it is supported on the symmetric subspace and invariant under collective unitaries \cite{Harrow}. Tracing out one copy gives $\pi_{j-1}(d_0)$ for $j\ge1$.

For a count vector $\mathbf m$ let $\mathcal L_{\mathbf m}$ be the set of strings of stored labels with those counts. Its size is $L_{\mathbf m}=N!/\prod_z m_z!$. In a reference ordering, group all systems with the same label. Their occupied space is contained in $\mathcal V_{\mathbf m}=\bigotimes_z\sym^{m_z}(\C^a)$. For a string $\mathbf z\in\mathcal L_{\mathbf m}$ let $\mathsf{Perm}_{\mathbf z}$ permute the grouped systems into the indicated order. For any vector $\ket\chi$ in $\mathcal V_{\mathbf m}$ define
\begin{equation}
 V_{\mathbf m}\ket\chi=\frac{1}{\sqrt{L_{\mathbf m}}}
 \sum_{\mathbf z\in\mathcal L_{\mathbf m}}\mathsf{Perm}_{\mathbf z}\ket\chi\otimes\ket{\mathbf z} .
 \label{eq:iso}
\end{equation}
Here the last register represents all stored environments. The strings are orthogonal and internal permutations act trivially on each group. Thus $V_{\mathbf m}$ is an isometry and distinct count vectors have orthogonal ranges. With $\ket{\chi_{\mathbf m}}=\bigotimes_z\ket{\psi_z}^{\otimes m_z}$,
\begin{equation}
 \ket\psi^{\otimes N}=\sum_{\mathbf m}
 \left(L_{\mathbf m}\prod_z p_z^{m_z}\right)^{1/2}
 V_{\mathbf m}\ket{\chi_{\mathbf m}} .
 \label{eq:sort}
\end{equation}
Only populated terms are included.

The fresh state $\tau_{AZ}^\psi$ is phase insensitive. Averaging independent relative phases in Eq.~\eqref{eq:rho} eliminates all terms connecting different count vectors. Within one block, measuring the stored labels gives a uniform ordering $\mathbf z$. Inverting $\mathsf{Perm}_{\mathbf z}$ restores the sorted state with all its correlations with $AZ$. Applying $V_{\mathbf m}$ recovers the original block. The maps can be extended arbitrarily to channels on unoccupied subspaces. Data processing in both directions proves that measuring the memory labels preserves $\wz$ and $\wa$. The same argument preserves the replication score in Eq.~\eqref{eq:fid}. For an output register $A'$ isomorphic to $A$, the mean overlap is the expectation of the operator exchanging $A'$ and the withheld $A$. Recovery on $M$ reproduces the joint input to this test for every subsequent replication channel.

For independent Haar directions, conditioning on $\mathbf m,z$ gives a product of $\pi_{m_y}(a)$ for all unmatched labels $y$, and $\pi_{m_z+1}(a)$ for the matched group including the fresh system. Removing the latter system replaces this last factor by $\pi_{m_z}(a)$. Both $S(MAZ)$ and $S(MZ)$ contain the classical entropy of $(\mathbf m,Z)$. For fixed counts and record $z$, both also contain $\log D_{m_y}(a)$ for each $y\ne z$. Subtraction leaves only the matched group, giving
\begin{equation}
 S(A|MZ)=\E\log\frac{D_{K+1}(a)}{D_K(a)} .
 \label{eq:sorted}
\end{equation}
With the fresh system traced out the sorted memory depends on $Z$ only through $\mathbf m$. Since $S(A|Z)=\log a$, these statements prove Eq.~\eqref{eq:struct}. To retain the averaged memory, the engine can resolve the orthogonal count sectors, invert the isometry on its range, perform the expansion, and reapply the isometry. Resolving only the counts preserves the superposition over orderings.

For an arbitrary prior, measure the stored labels and discard the unmatched systems. These operations can only increase $S(A|MZ)$. Condition on the labels. Let $\sigma_{k+1}$ denote the remaining state of the $k$ matches and the fresh system, and $\sigma_k$ its reduction to the matches. Both have symmetric support. The quantum relative entropy $\mathcal D(\sigma\Vert\omega)=\tr[\sigma(\log\sigma-\log\omega)]$ for reference state $\omega$ containing the support of $\sigma$ cannot increase under partial trace \cite{Lindblad}. Taking the reference states to be $\pi_{k+1}(a)$ and $\pi_k(a)$ gives
\begin{equation}
 S(\sigma_{k+1})-S(\sigma_k)
 \le\log\frac{D_{k+1}(a)}{D_k(a)} .
\end{equation}
Averaging and using Eq.~\eqref{eq:ret} proves Eq.~\eqref{eq:any}.

To compare a general prior with the Haar prior, define the global moment $\Omega_j(\mu)=\E_\mu\psi^{\otimes j}$ and let $\epsilon$ be the trace distance
\begin{equation}
 \epsilon=\tfrac12\|\Omega_{N+1}(\mu)-\pi_{N+1}(d)\|_1 ,
 \label{eq:moment}
\end{equation}
where the trace norm is defined in Sec.~\ref{sec:individual}. Monitoring and discarding registers contract trace distance. Denote the Haar prior by $\mu_{\rm H}$ and indicate the prior in parentheses. The conditional entropy continuity bound \cite{Winter} gives
\begin{align}
 |\wret(\mu)-\wret(\mu_{\rm H})|&\le\Gamma_a(\epsilon),\nonumber\\
 |\wa(\mu)-\wa(\mu_{\rm H})|&\le2\Gamma_a(\epsilon),
 \label{eq:continuity}
\end{align}
where $\Gamma_a(\epsilon)=2\epsilon\log a+(1+\epsilon)\htwo[\epsilon/(1+\epsilon)]$.

One use of the bound controls $S(A|MZ)$ and another controls $S(A|Z)$. A global state design of order $N+1$ has $\epsilon=0$. Agreement of a few moments of the projected ensemble alone does not imply this condition.

We now use the same sorting operation to prove Eqs.~\eqref{eq:dist} and \eqref{eq:gentle}. Choose a basis $\ket0,\ldots,\ket{a-1}$ of $A$ with reference level $\ket0$. Draw an independent Haar rotation $U_y^{\rm rand}$ for each possible record $y$. Apply $U_y^{\rm rand}$ to each stored system controlled coherently by its own environment label $y$, and $U_z^{\rm rand}$ to the fresh system for record $z$. For fixed $\psi,z$, write $\ket{\xi}=U_z^{\rm rand}\ket{\psi_z}$ and $q=|\langle0|\xi\rangle|^2$.

Sort by Eq.~\eqref{eq:iso} without measuring the counts. In a sector with $k=m_z$ the relevant space is $\sym^k(\C^a)\otimes\C^a$. Its fully symmetric subspace has normalized occupation basis $\ket{\mathbf n}_{k+1}$, with $\mathbf n=(n_0,\ldots,n_{a-1})$ and $\sum_i n_i=k+1$. Here $n_i$ counts systems in level $\ket i$. Let $\mathbf e_0$ be the unit vector of the reference occupation. On basis vectors with $n_0\ge1$ prescribe the transformation
\begin{equation}
 \ket{\mathbf n}_{k+1}\ \longmapsto\
 \ket{\mathbf n-\mathbf e_0}_k\ket0_A .
 \label{eq:shift}
\end{equation}
The images form an orthonormal basis of the subspace with fresh system in $\ket0$. Extend this map to a unitary on the relevant space. The $n_0=0$ vectors then map to states with the fresh system orthogonal to $\ket0$. Choose this extension once, independently of the rotations. Leave the other groups unchanged, reverse the sorting, and undo the stored rotations. All these steps can be performed at zero Hamiltonian.

For input $\ket{\xi}^{\otimes(k+1)}$, the occupation $n_0$ has distribution $\Bin(k+1,q)$. The probability of missing the reference level on output is $(1-q)^{k+1}$. For fixed $\psi,z$, averaging over $U_z^{\rm rand}$ makes $q$ a random variable of density $(a-1)(1-q)^{a-2}$ on $[0,1]$. Thus the mean failure probability in this sector is $(a-1)/(a+k)$. For any fixed source, averaging over counts and records gives a failure probability at most
\begin{equation}
 (a-1)\sum_{z:p_z>0}p_z\,\E_{\Bin(N,p_z)}
 \frac{1}{K+1}\le\alpha_N ,
 \label{eq:fail}
\end{equation}
by the binomial identity in Eq.~\eqref{eq:binomial}.

To bound the disturbance let $\gamma=\langle0|\xi\rangle/\sqrt q$ for $q>0$. Compare the output of Eq.~\eqref{eq:shift} to $\gamma\ket{\xi}^{\otimes k}\ket0_A$. For $n_0\ge1$ the coefficient in this comparison vector equals the actual output coefficient multiplied by $\sqrt{n_0/[(k+1)q]}$, by the multinomial expansion. For $n_0=0$ the comparison coefficient vanishes. The squared norm of the difference is therefore
\begin{align}
 \E_{\Bin(k+1,q)}
 \left(1-\sqrt{\frac{n_0}{(k+1)q}}\right)^2
 &\le\frac{1-q}{(k+1)q}.
 \label{eq:norm}
\end{align}
We used $(1-\sqrt s)^2\le(1-s)^2$ for $s\ge0$ and the binomial variance. The same $\gamma$ applies to every count sector for fixed rotations and $z$. The squared errors add with the sector probabilities because the sectors are orthogonal. Undoing the stored rotations restores the comparison memory to $\ket\psi^{\otimes N}$.

For $p_z>0$, Eq.~\eqref{eq:binomial} gives $\E[(K+1)^{-1}\mid p_Z=p_z]\le1/[(N+1)p_z]$. Averaging Eq.~\eqref{eq:norm} over $K$ and taking the square root thus bounds the norm error by $1/\sqrt{(N+1)p_zq}$. For unit vectors the trace distance between their projectors is at most the norm of their difference. Tracing out the fresh system can only decrease this distance. Since $\Pr(q\le s)\le(a-1)s$ for $0\le s\le1$, integration of the tail gives $\E q^{-1/2}\le2\sqrt{a-1}$. Convexity of trace distance and $\sum_z\sqrt{p_z}\le\sqrt b$ yield Eq.~\eqref{eq:dist}.

Exact averaged return follows separately. For the Haar ensemble the initial controlled rotations leave Eq.~\eqref{eq:rho} invariant for every choice of rotations. The transfer preserves each count sector and its probability at fixed $z$. Thus the Haar-averaged state immediately before the inverse rotations is independent of the chosen rotations. Averaging the inverse rotations on the memory makes each sorted group maximally mixed on its symmetric space by independent unitary invariance. This restores exactly the initial block for that sector and record. The random rotations require no pure ancillary state. The averaged channel is a finite convex combination of these unitary channels by compactness and finite dimensionality. A bath register with the corresponding Gibbs weights can control the unitary. Its marginal is unchanged, although it may become correlated with the output.

To extract work, raise all levels other than $\ket0$ by the energy $E_*=\kb\ln[(a-1)(1-\alpha_N)/\alpha_N]$. For the range $\alpha_N<1-1/a$ this gap is positive. The mean cost is at most $\alpha_N E_*$ by Eq.~\eqref{eq:fail}. Thermalize the system at this gap and return the gap quasistatically to zero. The mean work delivered in this last step is $\kb\ln[a(1-\alpha_N)]$. Subtracting the cost and dividing by $\unit$ proves Eq.~\eqref{eq:gentle}. The thermal steps act only on $A$ and fresh bath degrees of freedom. One can approximate the isothermal step by a sequence of small gap changes and swaps with finite Gibbs systems at the corresponding gaps. These operations leave $MZ$ unchanged.

\section{Copy scale and coherence beyond Haar sources}\label{app:coherence}

We first establish when a fixed gain requires order $b$ copies without assuming that the source is a global design. We then compare the work available before and after measuring the stored environments. Consider a general prior $\mu$ and a known measurement basis. Let $p_{\rm rep}=\E_\mu\sum_zp_z^2$ be the probability that two runs give the same record. For any prior the mean number of matches is $\bar K=Np_{\rm rep}$. To quantify how much the other branches reveal, remove branch $z$ from the source. With $Q_z=\id_A\otimes(\id_B-\prj z_B)$ let $\zeta_z=Q_z\psi Q_z/(1-p_z)$ be the normalized state that remains. If $p_z=1$, assign $\zeta_z$ a fixed pure state independent of the source. For the analysis, regard a full classical description of $\zeta_Z$ as a random variable and define
\begin{align}
 \vartheta_{Z,\zeta_Z}&=\E[\psi_Z\mid Z,\zeta_Z],\nonumber\\
 \delta_{\rm pred}&=\log a-\E S(\vartheta_{Z,\zeta_Z}).
 \label{eq:predictability}
\end{align}
Here $\psi_Z=\prj{\psi_Z}$ is the conditional state for the realized record. The inner average is over sources consistent with that record and the description of $\zeta_Z$. The outer average includes the physical record probabilities. The deficit $\delta_{\rm pred}$ vanishes precisely when this conditional mean state is maximally mixed almost surely.

With $\epsilon_N=\min\{1,\sqrt{\bar K}\}$ and $\Gamma_a$ from Eq.~\eqref{eq:continuity}, the work satisfies
\begin{align}
 \wa&\ge\log\frac{a}{1+(a-1)b/(N+1)}-\delta_{\rm pred},\nonumber\\
 \wa&\le\wret\le\delta_{\rm pred}+\Gamma_a(\epsilon_N).
 \label{eq:branchtest}
\end{align}
The upper bound fixes the copy scale but gives little information at moderate $\bar K$. At fixed $a$ and $\delta_{\rm pred}=0$ it decays as $\sqrt{\bar K}\log(1/\bar K)$ for $\bar K\to0$, whereas the Haar value is linear in $\bar K$ [Eq.~\eqref{eq:small}]. We first prove Eq.~\eqref{eq:branchtest} and then sharpen the upper bound.

For the lower bound, Eq.~\eqref{eq:binomial} gives
\[
 \E\frac{1}{K+1}
 =\frac{1}{N+1}\E_\mu\sum_z[1-(1-p_z)^{N+1}]
 \le\frac b{N+1}.
\]
Apply Jensen's inequality to Eq.~\eqref{eq:any} as in Eq.~\eqref{eq:bounds}. By concavity of entropy, the work $\log a-S(A|Z)$ available from the record alone lies between zero and $\delta_{\rm pred}$. Subtracting this work according to Eq.~\eqref{eq:ret} gives the first line of Eq.~\eqref{eq:branchtest} and also explains why $\wa\le\wret$.

For the upper bound compare Eq.~\eqref{eq:rho} with the state obtained by replacing each memory copy by $\zeta_Z$ before averaging, leaving $AZ$ unchanged. For $p_z<1$ the squared overlap of the two pure memory states is $(1-p_z)^N$. The trace distance between the two averaged states of $MAZ$ is therefore at most
\[
 \E\sqrt{1-(1-p_Z)^N}\le\sqrt{N\E p_Z}=\sqrt{\bar K},
\]
by convexity of trace distance, concavity of the square root, and Bernoulli's inequality $1-(1-p_Z)^N\le Np_Z$. Here $\E p_Z=p_{\rm rep}$. At $p_Z=1$ the distance is at most one for $N>0$, and at $N=0$ the memories are empty. The overall distance is thus at most $\epsilon_N$.

At fixed $Z$, the comparison state is a mixture of products $\zeta_Z^{\otimes N}\otimes\vartheta_{Z,\zeta_Z}$. Concavity of conditional entropy gives $S(A|MZ)\ge\E S(\vartheta_{Z,\zeta_Z})$ for this mixture, also for a continuous prior. Returning to Eq.~\eqref{eq:rho} changes the conditional entropy by at most $\Gamma_a(\epsilon_N)$ \cite{Winter}. Indeed, $\Gamma_a$ increases on $[0,1]$ since its derivative for $u>0$ is $2\log a+\log(1+1/u)$. This proves Eq.~\eqref{eq:branchtest}.

A sharper estimate follows by counting how many memory states can carry information about the selected branch. For a mean occupation $u\ge0$ define
\[
 s_{\rm occ}(a,u)=(a+u)\log(1+u/a)-u\log(u/a),
\]
with $s_{\rm occ}(a,0)=0$. Then
\begin{equation}
 \wret\le\delta_{\rm pred}+s_{\rm occ}(a,\bar K).
 \label{eq:occupation}
\end{equation}
For the proof, fix values $z,\zeta$ of $Z,\zeta_Z$. Denote the conditional state of the original memory and fresh system by
\[
 \varrho_{MA}=\E[\psi^{\otimes N}\otimes\psi_Z\mid Z=z,\zeta_Z=\zeta].
\]
This is a mixture of product states. By concavity $S(M|A)_{\varrho}\ge0$, so
\[
 S(A|M)_{\varrho}\ge S(\vartheta_{z,\zeta})-S(\varrho_M).
\]
A second use of concavity gives $S(A|MZ)\ge\E S(A|M)_{\varrho}$, where the average is over the conditioning variables. Equation~\eqref{eq:ret} now gives $\wret\le\delta_{\rm pred}+\E S(\varrho_M)$.

It remains to bound the memory entropy. At fixed $z,\zeta$, the component of each copy outside branch $z$ lies along a single known vector. The component in branch $z$ can occupy $a$ levels. In the symmetric space of $N$ copies, the sector with $k$ matches has at most $D_k(a)$ dimensions. Indeed, the other $N-k$ copies all occupy the same known vector. Dephasing between sectors cannot decrease the entropy. If $\varpi_k$ denotes the sector probability at fixed $z,\zeta$, the memory entropy is thus at most
\[
 -\sum_{k=0}^N \varpi_k\log\frac{\varpi_k}{D_k(a)} .
\]
For $0<v<1$ the negative binomial weights $D_k(a)(1-v)^a v^k$ sum to one over $k\ge0$ by the binomial series. Nonnegativity of the relative entropy of $\varpi_k$ with respect to these weights bounds the last expression by
\[
 -a\log(1-v)-\Big(\sum_k k \varpi_k\Big)\log v .
\]
Averaging replaces the conditional mean by $\bar K$. The derivative with respect to $v$ then has the sign of $(a+\bar K)v-\bar K$. The minimum at $v=\bar K/(a+\bar K)$ gives Eq.~\eqref{eq:occupation}, with the zero case obtained by continuity.

The occupation bound improves the continuity estimate throughout $0<u\le1$. Indeed,
\[
 s_{\rm occ}(a,u)\le u\log a+s_{\rm occ}(1,u)
                   \le\Gamma_a(\sqrt u).
\]
The first inequality follows because $(a+u)\log(1+u/a)$ decreases with $a$. The second uses $u\le\sqrt u$ and the increase of $s_{\rm occ}(1,u)=(1+u)\htwo[u/(1+u)]$ with $u$. For $u\ge1$ both upper bounds exceed $\log a$. At fixed $a$ and small $u$,
\[
 s_{\rm occ}(a,u)=u\log(1/u)+u\log(ae)+O_a(u^2),
\]
where the subscript on $O$ allows the constant to depend on $a$. If $p_{\rm rep}=O(1/b)$ and $\delta_{\rm pred}\to0$, the work thus vanishes when $N/b\to0$. The lower bound in Eq.~\eqref{eq:branchtest} reaches any fixed target between zero and $\log a$ for a sufficiently large constant multiple of $b$ copies.

To see why the logarithm in Eq.~\eqref{eq:occupation} can be necessary, take
\begin{equation}
 \ket\psi=b^{-1/2}\sum_z\ket{j_z}_A\ket z_B ,
 \label{eq:fixedphases}
\end{equation}
where each $\ket{j_z}$ is drawn independently and uniformly from the same orthonormal basis of $A$. Here $p_{\rm rep}=1/b$, $\bar K=x=N/b$, and $\delta_{\rm pred}=0$. The squared overlap with the uniform superposition of all $ab$ basis vectors is $1/a$ for every draw, compared with the Haar mean $1/(ab)$. Even the first global moment stays separated from Haar.

The relative phases in Eq.~\eqref{eq:fixedphases} are fixed, so the phase symmetry of Sec.~\ref{sec:matching} is absent. If the stored environments are measured in the record basis, one match reveals the fresh basis state and no match leaves it uniform. Denote the trajectory gain after measuring all stored environments by $w_A^{\rm meas}$. Here $w_A^{\rm meas}=[1-(1-1/b)^N]\log a$. Keeping the memory coherent can yield more.

For example, set $a=2$ and $N=1$. Take $j_z\in\{0,1\}$ and let $\ket{\mathrm{unif}}_B=b^{-1/2}\sum_z\ket z$. In the $\ket\pm$ basis of Sec.~\ref{sec:basis} the source reads
\[
 \ket\psi=\frac{\ket+\ket{\mathrm{unif}}_B}{\sqrt2}
       +\frac{1}{\sqrt{2b}}\sum_z(-1)^{j_z}\ket-\ket z .
\]
The nonzero eigenvalues of the averaged memory are $1/2$ and $1/(2b)$ with multiplicities one and $b$, respectively, since the random signs are independent. Conditioning also on the fresh qubit in its basis reveals one sign. The first component and the term with this sign now form a single coherent vector of squared norm $(b+1)/(2b)$. The other $b-1$ eigenvalues remain $1/(2b)$. Since the conditional qubit is classical in the $\ket0,\ket1$ basis, $\wa=S(M|Z)-S(M|AZ)$ is precisely this entropy decrease. Hence
\begin{equation}
 \wa=\frac{b+1}{2b}\htwo\!\left(\frac{1}{b+1}\right)
     =\frac{\log(eb)}{2b}+O(b^{-2}).
 \label{eq:phasegain}
\end{equation}
At $b=2$ the coherent gain is $\tfrac34\htwo(1/3)$ bits, compared with $1/2$ bit after measurement.

The effect persists for any number of copies. To find the spectrum for general $a$ and $N$, expand each system in the Fourier basis defined by
\[
 \ket j=a^{-1/2}\sum_{f=0}^{a-1}e^{2\pi i jf/a}\ket{\widetilde f},
 \qquad j=0,\ldots,a-1 .
\]
Each term in the $N$-copy expansion specifies $N$ pairs $(f,y)$, where $f$ is a Fourier index and $y$ an environment record. Its squared amplitude is $(ab)^{-N}$. Starting with $\mathbf Y=(Y_1,\ldots,Y_b)=0$, add $f$ to $Y_y$ modulo $a$ for each pair. The phase of the term is then $\exp(2\pi i\sum_y j_yY_y/a)$. We therefore draw the pairs independently and uniformly to compute the distribution of $\mathbf Y$.

Terms with the same $\mathbf Y$ add coherently to one vector. Different groups have disjoint support in the product basis. Averaging the independent $j_y$ removes all coherence between groups, so the nonzero eigenvalues of the memory are the probabilities of $\mathbf Y$. Conditioning on the fresh basis state fixes $j_z$. Now only the coordinates other than $z$, denoted by $\mathbf Y_{\setminus z}$, must agree for coherence to survive. The conditional eigenvalues are the probabilities of $\mathbf Y_{\setminus z}$. The entropy difference is the same for every $z$, giving
\begin{equation}
 \wa=S(Y_z\mid\mathbf Y_{\setminus z}).
 \label{eq:fourierwork}
\end{equation}

A visit to $z$ makes $Y_z$ uniform. The probability that this Fourier coordinate is nonzero is therefore
\[
 p_{\ne 0}\equiv\Pr(Y_z\ne 0)=(1-1/a)[1-(1-1/b)^N].
\]
For a symbol with $a-1$ equiprobable nonzero values of total probability $u$, the entropy is $h_a(u)=\htwo(u)+u\log(a-1)$. This reduces to the binary entropy for $a=2$.

For a lower bound on the conditional entropy, reveal the positions and values of all pairs with $f\ne0$ and $y\ne z$. This list determines $\mathbf Y_{\setminus z}$. The unrevealed pairs have either $f=0$ or $y=z$, giving $a+b-1$ possibilities. Their number $U$ has law $\Bin(N,(a+b-1)/(ab))$. Each such pair independently contributes zero to $Y_z$ with probability $b/(a+b-1)$ and each nonzero value with probability $1/(a+b-1)$. Equivalently, it replaces $Y_z$ by a uniform symbol with probability $a/(a+b-1)$ and otherwise leaves it unchanged. The conditional probability of $Y_z\ne0$ depends on the list only through $U$ and equals
\[
 p_{\ne 0\mid U}=(1-1/a)\left[1-\left(\frac{b-1}{a+b-1}\right)^U\right],
\]
with $p_{\ne 0\mid 0}=0$. Thus $\E p_{\ne 0\mid U}=p_{\ne 0}$. Since $U\le N$, Bernoulli's inequality gives $p_{\ne 0\mid U}\le U(a-1)/(a+b-1)\le(a-1)x$. For $x>0$ we obtain
\begin{equation}
 p_{\ne 0}\log(1/x)\le\E[h_a(p_{\ne 0\mid U})]\le\wa\le h_a(p_{\ne 0}).
 \label{eq:fouriersqueeze}
\end{equation}
The first inequality is useful for $x<1$. It follows from $h_a(u)\ge u\log[(a-1)/u]$ at $u=p_{\ne 0\mid U}$, with the value at zero defined by continuity. The other two inequalities follow because the list determines $\mathbf Y_{\setminus z}$ and conditioning reduces entropy.

By inclusion and exclusion, the probability of at least one visit lies between $x-\binom N2/b^2$ and $x$. Thus $p_{\ne 0}=(1-1/a)[x+O(x^2)]$ uniformly in $N$. For fixed $a$ both ends of Eq.~\eqref{eq:fouriersqueeze} give
\begin{equation}
 \wa=(1-1/a)x\log(1/x)+O_a(x),\qquad x\to0 .
 \label{eq:coherentlimit}
\end{equation}
In comparison, $w_A^{\rm meas}=x\log a+O_a(x^2)$. The ratio $\wa/s_{\rm occ}(a,x)$ therefore tends to $1-1/a$, including when $N$ grows with $b$. At a finite copy density, if $b\to\infty$ and $x\to x_0>0$, then $U/b\to x_0/a$ in probability since its mean tends to $x_0/a$ and its variance is at most $N/(4b^2)$. Both $p_{\ne 0\mid U}$ and $p_{\ne 0}$ converge to $(1-1/a)(1-e^{-x_0})$. Continuity and boundedness of the entropy together with the last two inequalities in Eq.~\eqref{eq:fouriersqueeze} give $\wa\to h_a[(1-1/a)(1-e^{-x_0})]$.

The linear upper bound after measurement holds for every prior with $\delta_{\rm pred}=0$. Let $p_{\rm hit}=\Pr(K>0)\le\bar K$. For any such prior,
\begin{align}
 g(1)p_{\rm hit}\le w_A^{\rm meas}
 &\le p_{\rm hit}\log(ae),\nonumber\\
 \wa&\le p_{\rm hit}\log(ae)+\htwo(p_{\rm hit}).
 \label{eq:hit}
\end{align}
Indeed, $\vartheta_{z,\zeta}=\id_A/a$ almost surely, so $S(A|Z)=\log a$. The proof of Eq.~\eqref{eq:any} starts by measuring the stored environments. Hence $w_A^{\rm meas}\ge\E g(K)\ge g(1)p_{\rm hit}$.

For the upper bounds, fix $z,\zeta$ as in the proof of Eq.~\eqref{eq:occupation}. First dephase the memory only between the sectors $K=0$ and $K>0$. Let $p_*$ be the conditional probability of a match. In the absence of a match the memory is $\zeta^{\otimes N}$, independent of the fresh system. The fresh state $\rho_0$ in this sector can depend on the absence of a match, but $(1-p_*)\rho_0\le\id_A/a$. Its largest eigenvalue therefore gives $S(\rho_0)\ge\log a+\log(1-p_*)$. In the other sector the joint state remains separable, so its conditional entropy is nonnegative. After this binary dephasing the deficit of $S(A|M)$ from $\log a$ is at most
\[
 p_*\log a-(1-p_*)\log(1-p_*)\le p_*\log(ae),
\]
with endpoints understood by continuity. Measuring the full record string can only decrease the gain further.

Binary dephasing increases $S(MA)$ by at most $\htwo(p_*)$. To see this, copy the sector index coherently to a pure auxiliary qubit and use the entropy triangle inequality before discarding it. Since $S(M)$ cannot decrease under dephasing, the original conditional entropy can be smaller by at most $\htwo(p_*)$. Finally use concavity of conditional entropy to mix over $\zeta$ and concavity of $\htwo$ to average over $z,\zeta$. This proves Eq.~\eqref{eq:hit}. At fixed $a$, the ratio of coherent to measured gain can therefore grow at most logarithmically in $1/p_{\rm hit}$ as $p_{\rm hit}\to0$. For the source in Eq.~\eqref{eq:fixedphases}, $p_{\rm hit}=1-(1-1/b)^N\sim x$ as $x\to0$. Equation~\eqref{eq:coherentlimit} therefore attains this order.

\section{Copy requirements and variation among sources}\label{app:scales}

The probability $p_Z$ of the realized record is itself a random variable. Conditional on $p_Z$, the binomial identity $\binom Nk/(k+1)=\binom{N+1}{k+1}/(N+1)$ gives
\begin{equation}
 \E[(K+1)^{-1}|p_Z]=\frac{1-(1-p_Z)^{N+1}}{(N+1)p_Z}.\label{eq:binomial}
\end{equation}
In averaging over $Z$, its probability cancels the denominator $p_Z$. For the Haar prior $\E_\mu(1-p_z)^{N+1}=(d-a)_{N+1}/(d)_{N+1}$. This proves Eq.~\eqref{eq:reciprocal}. The ratio can be written
\begin{equation}
 \frac{(d-a)_a}{(d-a+N+1)_a}\le(1+x/a)^{-a}.
 \label{eq:ratio}
\end{equation}
Each factor is at most $d/(d+N)$, and the numerator vanishes if $b=1$. At fixed $a$ and $x>0$, the inequality becomes an equality in the limit $b\to\infty$. This gives the lower curve of each band in Fig.~\ref{fig:bounds}. For completeness, in this limit the match law becomes
\begin{equation}
 \Pr(K=k)\longrightarrow
 \binom{a+k}{k}\left(\frac{a}{a+x}\right)^{a+1}
 \left(\frac{x}{a+x}\right)^k .
 \label{eq:nb}
\end{equation}
Indeed, $\Pr(K=0)=(d-a)_{a+1}/(d-a+N)_{a+1}$ for $b>1$, and the ratio of consecutive probabilities in Eq.~\eqref{eq:bb} tends to $(a+k+1)x/[(k+1)(a+x)]$.

For $x\ll1$, conditioning on $p_Z$ gives
\begin{equation}
 \E[K(K-1)]=N(N-1)\frac{(a+1)(a+2)}{(d+1)(d+2)}.
\end{equation}
For $k\ge2$, $g(k)\le\log(k+1)\le k\le k(k-1)$. This bounds the multiple-match contribution and the error in replacing $\Pr(K=1)$ by $\bar K$ by terms of order $x^2$. Expanding the last term of Eq.~\eqref{eq:total} gives Eq.~\eqref{eq:small}.

For $u\ge0$ the derivative $g'(u)=(a-1)/[(\ln 2)(u+1)(u+a)]$ is positive and decreasing. Applying Jensen's inequality to $g(K)$ and to $\log[1+(a-1)/(K+1)]$ gives Eq.~\eqref{eq:bounds}. The same inequality applied to $\log(K+1)$ yields Eq.~\eqref{eq:totalbound}. Since $\eta_N\le1/x$ and $\bar K\le x(1+1/a)$ for $x>0$,
\begin{equation}
 \log\frac{ax}{a-1+x}\le\wa\le\log[1+x(1+1/a)] .
\end{equation}
Expanding both sides for $1\ll x\ll a$ proves Eq.~\eqref{eq:mid}. If $x/\sqrt a$ tends to a positive constant, $\wa-\tfrac12\log a$ tends to the logarithm of that constant. The work increases with $N$ because each added copy can only increase $K$. Taking ratios $x/\sqrt a$ just below and above unity therefore proves the half-work threshold.

For $x/a\to c>0$ and $a\to\infty$, $\bar K/a\to c$ and Eq.~\eqref{eq:ratio} gives $a\eta_N\to1/c$. The deficit lies between $\log[1+(a-1)/(1+\bar K)]$ and $\log[1+(a-1)\eta_N]$. Their common limit proves Eq.~\eqref{eq:crossover}. Monotonicity again allows inversion at any fixed positive deficit.

For $x\gg a$, the inequality $(k+1)^{-2}\le2/[(k+1)(k+2)]$ and completion of the binomial sum of order $N+2$ give
\begin{align}
 \E[(K+1)^{-2}]&\le\frac{2\E[p_Z^{-2}]}{(N+1)(N+2)}\nonumber\\
 &=\frac{2b(d-1)}{(a-1)(N+1)(N+2)}.
\end{align}
For $b>1$ the last line follows from the beta moment of $p_Z$. It holds for $b=1$ as well since $p_Z=1$. Equation~\eqref{eq:ratio} implies $\eta_N=1/x+O(1/x^2)$ in this regime. With $v=(a-1)/(K+1)$, the bounds $0\le v-\ln(1+v)\le v^2/2$ now give Eq.~\eqref{eq:late}.

To obtain the record limit write $S(p)=-\sum_zp_z\log p_z$ for the Shannon entropy of the record distribution, with $0\log0=0$. The predictive probabilities $(a+m_z)/(d+N)$ converge to $p_z$ almost surely at fixed dimensions. Their entropy is bounded by $\log b$. Hence $\wz\to\log b-\E_\mu S(p)$. For real $s>0$, the beta integral gives
\begin{equation}
 \E_\mu p_z^s=\prod_{j=a}^{d-1}\frac{j}{j+s}.
\end{equation}
The empty product is one. Differentiating at $s=1$ gives $\E_\mu p_z\ln p_z=(\mathcal H_a-\mathcal H_d)/b$, which proves Eq.~\eqref{eq:record}.

We turn to the extremes in Eq.~\eqref{eq:minimax}. Define $f_N(u)=u\,\E_{\Bin(N,u)}g(K)$, so that $G_N(p)=\sum_z f_N(p_z)$. Let $\lambda(0)=0$ and $\lambda(s)=s\log[as/(s+a-1)]$ for $s>0$. The binomial identity $j\binom{N+1}j=(N+1)\binom N{j-1}$ gives
\begin{equation}
 f_N(u)=\frac{1}{N+1}\sum_{j=0}^{N+1}
 \binom{N+1}j u^j(1-u)^{N+1-j}\lambda(j).
\end{equation}
The extension at zero is continuous and
\begin{equation}
 \lambda''(s)=\frac{(a-1)^2}{(\ln2)s(s+a-1)^2}>0 .
\end{equation}
Thus the forward differences $\Delta\lambda(j)=\lambda(j+1)-\lambda(j)$ increase with $j$. The derivative $f_N'(u)$ is their binomial average of order $N$, obtained by differentiating the sum. Increasing $u$ increases the number of successes in a coupling using the same independent uniform random numbers for the trials. Hence $f_N'$ is nondecreasing. Jensen's inequality yields $\sum_z f_N(p_z)\ge b f_N(1/b)$, and $g(K)\le g(N)$ gives the other extreme.

One can also quantify the spread of these conditional means. If $f_N(u)=\sum_{i=1}^{N+1}\beta_i u^i$, the Dirichlet moments give
\begin{equation}
 \E_\mu G_N^2=\sum_{i,j=1}^{N+1}\beta_i \beta_j
 \frac{b(a)_{i+j}+b(b-1)(a)_i(a)_j}{(d)_{i+j}}.
 \label{eq:second}
\end{equation}
Subtracting $\wa^2$ gives the Haar variance of $G_N$. A simpler bound, uniform in the memory size, is
\begin{equation}
 \var_\mu G_N\le\frac{(\log a+1/\ln2)^2}{2d-1}.
 \label{eq:varg}
\end{equation}
This variance measures differences among sources, with fluctuations at fixed source averaged out. The uniform bound can be quite loose for two qubits. For $a=b=2$ and $N=1$, Eq.~\eqref{eq:second} gives $\var_\mu G_1=2[\log(4/3)]^2/175$, whereas Eq.~\eqref{eq:varg} gives an upper bound of $(1+1/\ln2)^2/7$.

To prove Eq.~\eqref{eq:varg}, note that $\Delta\lambda(0)=0$ and, for $j\ge1$,
\begin{equation}
 \Delta\lambda(j)=g(j)+j[g(j)-g(j-1)]\le\log a+1/\ln2,
\end{equation}
since $g(j)-g(j-1)\le\log(1+1/j)$. For two probability vectors $p,p'$ the derivative range times their total variation distance $\tfrac12\sum_z|p_z-p'_z|$ bounds $|G_N(p)-G_N(p')|$, using $\sum_z(p_z-p'_z)=0$. This distance is at most the Euclidean distance between the source vectors.

A Haar vector is uniform on the real unit sphere in $2d$ dimensions. The sphere Poincar\'e inequality bounds the variance by the squared Lipschitz constant divided by $2d-1$, the first nonzero eigenvalue of the negative spherical Laplacian. This proves Eq.~\eqref{eq:varg}. More generally let $w_{\rm span}$ be the spectral range in bits of the Hermitian operator representing a fixed protocol's linear mean work on all $N+1$ inputs, including the measurement. As in Sec.~\ref{sec:individual}, let $w(\psi)$ be the mean given $\psi$. For another source $\phi$, the change in this mean is at most $w_{\rm span}$ times the trace distance
\begin{equation}
 \sqrt{1-|\langle\psi|\phi\rangle|^{2(N+1)}}
 \le\sqrt{N+1}\,\|\ket\psi-\ket\phi\|_2 ,
\end{equation}
where $\|\cdot\|_2$ is the Euclidean norm. The same inequality on the sphere gives $\var_\mu w(\psi)\le w_{\rm span}^2(N+1)/(2d-1)$.

\section{Work with a hidden measurement basis}\label{app:hidden}

We suppress the independent record. Equation~\eqref{eq:J} is the partial trace of $\pi_{N+1}(d)$ over the last environment. Let $\mathcal X_i$ exchange $A_i$ with the fresh $A$, let $\mathcal X=\sum_{i=1}^N \mathcal X_i$, and set $\Pi_{MA}=\Pi_N(d)\otimes\id_A$. The sum $\mathcal X$ commutes with $\Pi_{MA}$ because permutations of the stored pairs merely permute its terms. Group the permutations in $\Pi_{N+1}(d)$ by which pair exchanges with the last pair. Tracing out the fresh $B$ gives a factor $b$ for the identity representative and leaves $\mathcal X_i$ for each whole-pair exchange. Using $(N+1)D_{N+1}(d)=(d+N)D_N(d)$ gives
\begin{equation}
 J_{MA}=\frac{\Pi_{MA}(b\id_{MA}+\mathcal X)}{(d+N)D_N(d)} .
 \label{eq:swap}
\end{equation}
For $a=b=2$ and $N=1$, the triplet and singlet of the two system qubits carry eigenvalues $3/20$ and $1/20$, respectively. Including the stored environment gives multiplicities six and two. Thus $\wh=\tfrac{9}{10}\log(6/5)+\tfrac{1}{10}\log(2/5)$ bits.

Write $\langle\cdot\rangle$ for expectation in $\Pi_{MA}/[aD_N(d)]$. Each swap has mean $1/a$. For $i\ne j$, tracing $\mathcal X_i\mathcal X_j$ over $A$ gives the swap between $A_i$ and $A_j$. Its mean on two joint copies equals the mean reduced purity $(a+b)/(d+1)$ \cite{Lubkin}, obtained by tracing that swap against $\pi_2(d)$. Thus
\begin{align}
 \langle\mathcal X^2\rangle
 &=N+\frac{N(N-1)(a+b)}{a(d+1)},\nonumber\\
 aD_N(d)\tr J_{MA}^2
 &=1+\frac{N(a^2-1)}{(d+1)(d+N)} .
 \label{eq:purity}
\end{align}
Since $S(J_{MA})\ge-\log\tr J_{MA}^2$, Eq.~\eqref{eq:hid} follows.

For an exact limit, evaluate $S(A|M)$ on $J_{MA}$. If the source were additionally revealed as a classical variable, this conditional entropy would be $\E_\mu S(\rho_A^\psi)$. Conditioning cannot increase entropy, so the latter is a lower bound. For the reverse bound consider a measurement on the symmetric space of $M$ whose estimates are pure states $\ket\phi$ on $AB$, with projectors $\phi=\prj\phi$. Its operator density is $D_N(d)\phi^{\otimes N}$ relative to normalized Haar measure. The Haar moment identity in Appendix~\ref{app:sym} gives resolution of the identity on the occupied space. For a Haar input the estimates are uniformly distributed. Given the estimate $\phi$, the posterior weight of $\psi$ is proportional to $|\langle\phi|\psi\rangle|^{2N}$. Its mean joint state is
\begin{equation}
 \frac{N\phi+\id_{AB}}{N+d}.
\end{equation}
Indeed the mean overlap with $\phi$ is the moment ratio $D_N(d)/D_{N+1}(d)=(N+1)/(N+d)$, and the complementary directions are equivalent. With $\rho_A^\phi=\tr_B\phi$, the entropy after this measurement bounds the original conditional entropy from above,
\begin{equation}
 \E_\mu S(\rho_A^\psi)\le S(A|M)\le
 \E_\mu S\!\left(\frac{N\rho_A^\phi+b\id_A}{N+d}\right),
 \label{eq:squeeze}
\end{equation}
where the last average is over $\phi$. The two ends converge to the same value by continuity and boundedness of the entropy. The measurement here bounds a state function and need not be performed by the engine. As $\wh=\log a-S(A|M)$, this proves Eq.~\eqref{eq:page}.

Let $d_{\min}=\min(a,b)$ and $d_{\max}=\max(a,b)$. Page's formula \cite{Page,Sen} gives
\begin{equation}
 \E_\mu S(\rho_A^\psi)=
 \frac{\mathcal H_d-\mathcal H_{d_{\max}}-(d_{\min}-1)/(2d_{\max})}{\ln 2}.
 \label{eq:pages}
\end{equation}
For fixed $a$ and large $b$, the limiting gain in Eq.~\eqref{eq:page} is $(a^2-1)/(2ab\ln2)+O(b^{-2})$. This also shows that the order in $b$ of the uniform bound in Eq.~\eqref{eq:hid} is attained.

\section{Computational restriction on feedback}\label{app:comp}

Let $\ell$ be a positive integer and $\mathcal P_\ell$ a public permutation of $\ell$-bit strings, computable by a uniform polynomial-size reversible circuit. Assume any uniform quantum polynomial-time algorithm inverts it on a uniform input with at most negligible probability. A function of $\ell$ is negligible if it eventually falls below every positive inverse polynomial. All polynomial bounds below refer to $\ell$.

Use independent uniform superpositions of strings $\mathbf u,\mathbf v$ of length $\ell$. Compute $\mathcal P_\ell(\mathbf u)$ and $\mathbf u\cdot\mathbf v$, with the dot denoting the binary inner product modulo two. Uncompute the scratch registers and apply a Hadamard gate to each bit of the $\mathbf u$ register. Denoting its output string by $\mathbf s$, the source is
\begin{align}
 \ket{\Phi_\ell}&=2^{-3\ell/2}\!\!\sum_{\mathbf u,\mathbf v,\mathbf s}
 (-1)^{\mathbf u\cdot\mathbf s}\ket{\mathbf u\cdot\mathbf v}_A
 \nonumber\\[-2pt]
 &\hspace{37mm}\otimes
 \ket{\mathcal P_\ell(\mathbf u),\mathbf v,\mathbf s}_B .
 \label{eq:hard}
\end{align}
The three strings in $B$ give a uniform record $(\mathbf y,\mathbf v,\mathbf s)$ in the computational basis. Since $\mathbf y=\mathcal P_\ell(\mathbf u)$ fixes $\mathbf u$, the conditional qubit is the bit $\mathcal P_\ell^{-1}(\mathbf y)\cdot\mathbf v$. The Hadamards have removed the direct copy of the preimage from the record.

We allow polynomially many memory copies. Require a uniform quantum polynomial-time simulation of the engine on all inputs, including its output memory and classical work readout, to negligible trace-distance error. The readout $w_{\rm out}$ in bits has $|w_{\rm out}|\le w_\ell^{\rm lim}$ for a known positive polynomial $w_\ell^{\rm lim}$ and is encoded to negligible rounding error. The second-law mean-work bound must hold on every input, accounting for all ancillary resources. On the actual input the output memory must pass projection onto $\ket{\Phi_\ell}^{\otimes N}$ except with negligible probability.

We follow the strategy of Zhao, Zhang, and Preskill \cite{Zhao}, who use the success and work cost of erasure to distinguish pseudorandom states from Haar-random states. Here we test the return of the memory and use the bounded work readout to distinguish a qubit correlated with its record from an independent fair bit.

Replace the conditional bit by an independent fair bit. The quantum Goldreich--Levin theorem \cite{GL} implies that these two input ensembles are computationally indistinguishable. Specifically, a distinguisher could be given a uniform candidate bit and used to predict that candidate on acceptance and its complement on rejection. The advantage over guessing equals the acceptance probability difference, up to sign. A nonnegligible advantage would permit inversion. The independent string $\mathbf s$ and all memory copies are efficiently preparable from the public circuit.

Apply the inverse preparation circuit to each output memory copy and test for all zeros. This efficient test must have negligible failure probability $\epsilon_M$ on the replacement input as well. Dephasing between the target vector and its complement bounds the final memory entropy by
\begin{equation}
 S(M)_{\rm final}\le \htwo(\epsilon_M)+\epsilon_M N\log d .
\end{equation}
Here $d=2^{3\ell+1}$, so the right side is negligible. The replacement input has pure memory and maximally mixed $AZ$. Subadditivity therefore bounds the possible entropy increase of $MAZ$ by this same negligible quantity. Finally, accepting with probability $(1+w_{\rm out}/w_\ell^{\rm lim})/2$ converts any nonnegligible difference in mean work into a distinguisher. Hence the true input also yields at most negligible mean work under these assumptions.

\end{document}